\documentclass[aps,prl,reprint,10pt,twocolumn,superscriptaddress,floatfix,longbibliography]{revtex4-2}
\usepackage{amsmath,amssymb,bm,graphicx,mathrsfs,microtype}
\usepackage[colorlinks=true,citecolor=blue,urlcolor=blue,linkcolor=blue]{hyperref}
\usepackage[dvipsnames]{xcolor}
\usepackage{tikz}
\usepackage{tikz-3dplot}
\usetikzlibrary{arrows.meta,calc,3d}

\newcommand{\mav}{m_{\gamma'}}
\newcommand{\mpbh}{M_{\rm PBH}}

\newcommand{\Rstar}{R_\star}

\newcommand{\ma}{m_{\gamma'}}
\newcommand{\spin}{\tilde a}

\begin{document}

\title{Superradiant dark photon clouds around slowly spinning primordial black holes}
\author{Nuno P.~Branco}
\email{nuno.branco@student.fis.uc.pt}
\affiliation{Univ Coimbra, Faculdade de Ci\^encias e Tecnologia da Universidade de Coimbra and CFisUC, Rua Larga, 3004-516 Coimbra, Portugal}
\author{Jo\~ao G.~Rosa}
\email{jgrosa@uc.pt}
\affiliation{Univ Coimbra, Faculdade de Ci\^encias e Tecnologia da Universidade de Coimbra and CFisUC, Rua Larga, 3004-516 Coimbra, Portugal}
\date{\today}

\begin{abstract}

We show that sub-solar mass primordial black 
holes (PBHs) can grow cosmologically stable dark photon clouds around them through rotational superradiance, even for the sub-percent level spin parameters expected in standard PBH formation scenarios. This holds for a broad range of dark photon masses above the well-studied ultralight regime. Primordial dark photon clouds are stable against self-gravitational scattering processes and gravitational wave emission in most of the parameter space, and superradiant growth is generically not quenched by medium effects given current bounds on the kinetic mixing with the Standard Model photon. Self-interactions potentially induced by electrons, a dark Higgs scalar or a dark fermion have a negligible effect for a small dark U(1) gauge coupling above the Weak Gravity Conjecture bound. We further propose a potentially detectable signature of dark photon clouds in the $10-100\;\mu$eV range and sub-planetary mass PBHs, corresponding to double ultra-fast radio bursts in rare PBH-neutron star encounters.
\end{abstract}

\maketitle

\noindent\textbf{\textit{Introduction.---}} 
Black hole (BH) superradiance has attracted significant
interest in the literature due to its potential to probe
the existence and phenomenological properties of exotic
ultralight fields, such as axions or dark photons (DPs) \cite{Dolan:2007mj, Arvanitaki:2009fg, Arvanitaki:2010sy, Rosa:2011my, Dolan:2012yt, Rosa:2012uz, Pani:2012bp, Witek:2012tr, Brito:2014wla, Arvanitaki:2015, Arvanitaki:2016qwi,  Brito:2017wnc, Rosa:2017ury, Baumann:2018vus, Ikeda:2018nhb, Berti:2019wnn, Baumann:2019eav, Cardoso:2018ProcaSR, Edwards:2019tzf,Mehta:2020kwu,Blas:2020nbs, Tong:2022bbl, Siemonsen:2022ivj,  Brito:2013wya,Baryakhtar:2017ngi,Caputo:2021efm, Neves:2025}. This amplification phenomenon leads to exponential particle production in gravitationally quasi-bound states around a BH, powered by its rotational energy. As such, most works in the literature have focused on fast-spinning BHs, particularly stellar-mass and supermassive BHs, the existence of which is strongly supported by electromagnetic and gravitational wave observations. 

This is somewhat limiting, given that superradiance is only efficient for values of the dimensionless mass coupling $\alpha = \mu M_{\rm BH}/M_{\rm Pl}^2\lesssim 1$, with $M_{\rm BH}$ and $\mu$ denoting the BH and field mass, respectively, and $M_{\rm Pl}$ the Planck mass. Thus, for $M_{\rm BH}\gtrsim M_\odot$, superradiance requires ultralight fields with $\mu\lesssim 10^{-10}$ eV, several orders of magnitude below the mass of any known particle.

We may alternatively consider sub-solar mass primordial black holes (PBHs) \cite{Zeldovich:1967lct, Hawking:1971ei,CarrHawking1974,Carr1975,Chapline:1975ojl}. These are predicted to have formed in the early universe from the gravitational collapse of overdense regions in several cosmological scenarios (see e.g.~\cite{CarrKuhnel2020,GreenKavanagh2021,Carr:2026hot} for recent reviews). In particular, three independent gravitational microlensing surveys---OGLE \cite{Niikura2019}, HSC-Subaru \cite{Sugiyama:2026kpv} and the Nancy Grace Roman Space Telescope \cite{Rubin:2026apu}---have identified event candidates that could potentially be explained by PBHs in the (sub-)planetary mass range accounting for $\mathcal{O}(1-10)\%$ of the dark matter. While this interpretation is naturally under scrutiny \cite{Mroz:2025aor, Mroz:2024wia, MrozUdalski2026}, this motivates a closer look into PBH superradiance in this mass window.

However, in the simplest PBH formation scenarios where collapse occurs in the early radiation-dominated epoch, the ambient relativistic pressure leads to an almost spherical gravitational collapse. As a result, PBHs form with very small angular momentum, characterized by a dimensionless spin parameter $\tilde{a}\sim 10^{-3}-10^{-2}$, the upper bound corresponding to broad primordial curvature spectra \footnote{For instance, integrating
the analytical spin distribution of Ref.~\cite{DeLuca2019}
for $\gamma=0.82$ (corresponding to a broad log-normal
primordial power spectrum), $\nu=7.5$ and
$A(\eta_H)=10^{-2}$ in their notation, we find that
approximately $80\%$ of PBHs have initial spins
$\tilde{a}\geq5\times10^{-3}$.}. PBH superradiance studies in the literature have, so far, considered larger PBH spins, either assuming non-standard formation scenarios \cite{Ferraz:2020zgi,Bernal:2022oha,MarchRussell:2022ProcaStars,
Ghoshal:2023fno,Branco:2023AxionSR} or a dynamical spin-up e.g.~from PBH mergers~\cite{Rosa:2017ury} or scalar Hawking emission \cite{Calza:2023rjt,Gorgulho:2026psp}. In this Letter, we show for the first time that PBH superradiance can be efficient for sub-percent level natal PBH spins, with $\alpha\sim 10^{-4}-10^{-3}$, leading to cosmologically stable clouds.

Dark photons (DPs), which may kinetically mix with ordinary photons, appear in several extensions of the Standard Model, arising naturally in theories with additional (spontaneously broken) Abelian gauge symmetries and providing a portal to otherwise hidden sectors (see  e.g.~\cite{Caputo:2021eaa} and references therein). Superradiance is much more efficient for massive spin-1 
fields than e.g.~scalar fields, since a vector field can carry the angular momentum required for superradiance in an orbital $s$-wave, which has a larger overlap with the BH horizon and may more easily tap into its rotational power \cite{Rosa:2012uz, Pani:2012VectorSR, East:2017ovw, Baryakhtar:2017ngi,
Cardoso:2018ProcaSR, Dolan:2018dqv, Baryakhtar:2026xkb}.

This opens up a new avenue for BH superradiance, probing new particles above the ultralight mass range. Motivated by the above-mentioned microlensing observations and the significant developments expected in radio astronomy over the next decade with the Square Kilometre Array (SKA) observatory, we discuss a potential signature of superradiant clouds of DPs in the $10-100\; \mu$eV mass range around slowly spinning PBHs in the sub-planetary mass range, which may account for a small fraction of dark matter, $f_{\rm PBH}\lesssim 10^{-3}$ \cite{Niikura2019, Mroz:2024wia} or possibly higher \cite{Sugiyama:2026kpv}. We will show that resonant DP-to-photon conversion may occur twice when a DP cloud bound to a PBH crosses the magnetosphere of a neutron star (NS), leading to double ultra-fast radio bursts (DURBs). We estimate these to be rare but very bright events, with a separation between two narrow radio pulses of $\mathcal{O}(1-10)$ ms, and show that they may be within the reach of the SKA, at least within the linear conversion regime.

We will use natural units ($\hbar=c=k_B=1$) by default.

\vfill

\noindent\textit{\textbf{DP cloud formation and survival.}}--- 
For a DP of mass $\mu=m_{\gamma'}$, the quasi-bound state frequency spectrum resembles that of a hydrogen atom with the PBH playing the role of the nucleus, $\omega_R\simeq m_{\gamma'}(1-\alpha^2/2)$, in the non-relativistic regime $\alpha\ll1$ ~\cite{Pani:2012VectorSR,Baryakhtar:2017ngi,Cardoso:2018ProcaSR}. Superradiant instabilities occur for $\omega_R<m\Omega_H$, where $\Omega_H$ is the  horizon's angular velocity and $m$ the  azimuthal angular momentum number of the bound state. In this regime the quasi-bound states have a positive imaginary frequency, which leads to an exponential growth of their occupation number, $N_{\gamma'}\propto e^{\Gamma_{\rm SR}t}$. The dominant superradiant mode has quantum numbers $(j,\ell,m)=(1,0,1)$ and a growth rate given approximately by \cite{MarchRussell:2022ProcaStars}:
\begin{equation}
\Gamma_{\rm SR}\simeq
4\alpha^6 \left(
\tilde a-\tilde{a}_c 
\right)
 m_{\gamma'},
\label{eq:vector_growth_rate}
\end{equation}
where $\tilde{a}_c\simeq 4\alpha$ is the critical PBH spin parameter that saturates the superradiance condition, $\omega_R=\Omega_H$ for $m=1$. Note that superradiance occurs only for $\tilde{a}_c<\tilde{a}$, which implies $\alpha\lesssim  10^{-3}$ for $\tilde{a}\lesssim 0.01$. The size of the DP cloud is set by the gravitational Bohr radius
$R_\star=(\alpha m_{\gamma'})^{-1}$, with a density profile
$\rho_{\rm cl}(r)=M_{\rm cl}e^{-2r/R_\star}/
(\pi R_\star^3)$~\cite{Baryakhtar:2017ngi}.

In the free-field limit, which we discuss below, a DP cloud grows by extracting the PBH's angular momentum until the superradiance condition is saturated, reaching a maximum occupation number
\begin{equation}
N_{\rm max}\simeq
\left(\tilde a-\tilde a_{\rm c}\right)(M_{\rm PBH}/M_{\rm Pl})^2,
\label{eq:maximum_number}
\end{equation}
after a time $t_{\rm sat}=\ln N_{\rm max}/\Gamma_{\rm SR}$, corresponding to $\mathcal{O}(100)$ e-foldings of superradiant amplification in the mass range of interest, which we require to be less than the age of the universe. The corresponding cloud mass is then $M_{\rm cl}\simeq m_{\gamma'}N_{\rm max}\simeq\alpha (\tilde a -\tilde a_{\rm c})M_{\rm PBH}$, noting that for $\alpha\ll1$ the PBH mass loss is negligible.

\begin{figure}
\includegraphics[width=0.9\columnwidth]{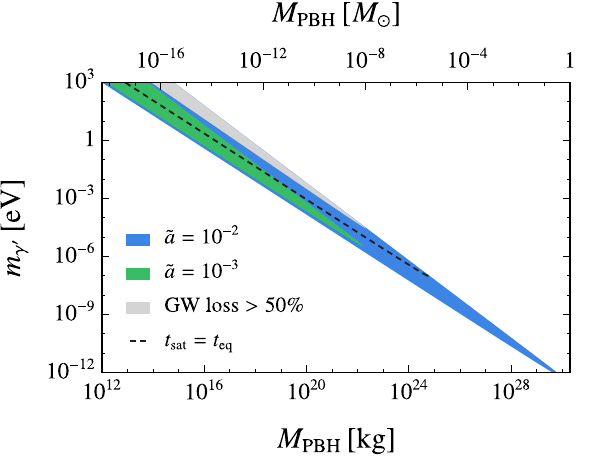}
\caption{Values of the PBH and DP masses for which superradiant clouds can form within the age of the universe for $\tilde{a}=10^{-3}$ (green) and $10^{-2}$ (blue). In the latter case, regions above (below) the dashed black line correspond to clouds forming during the radiation (matter) era, whereas for $\tilde{a}=10^{-3}$ all clouds form in the matter era. The gray region corresponds to clouds depleted by more than 50\% by gravitational wave emission up to the present day, for $\tilde{a}=10^{-2}$.}
\label{fig:DP superradiance}
\end{figure}

In Fig. \ref{fig:DP superradiance} we show the values of the PBH and DP masses leading to full cloud growth for $\tilde{a}=10^{-3}$ (green) and $\tilde{a}=10^{-2}$ (blue). We see that DP superradiance with low PBH spins requires sub-solar mass PBHs. In addition, since PBHs with $\lesssim 10^{12}$ kg are expected to evaporate before the present day, we focus on $m_{\gamma'}\lesssim 1$ keV.

We note that PBH superradiance is much less efficient for scalar fields, given the additional $\alpha^2/96$ suppression of the superradiant growth rate of its leading $\ell=m=1$ mode. For instance, scalar clouds can grow with $\tilde{a}=10^{-2}$ but only in a parametric range comparable with the DP case with $\tilde{a}=10^{-3}$.

For more realistic predictions, we need to go beyond the free-field limit. In particular, self-interactions have been shown to prevent the full growth of superradiant clouds in the scalar case \cite{Baryakhtar:2020self}. In the case of DPs, although U(1) gauge invariance prevents a self-interaction term in the Lagrangian, an effective term is generated upon integrating out any massive particles charged under the gauge symmetry. This includes the effects of a Higgs-like scalar spontaneously breaking the gauge symmetry, which induces quartic self-interactions already at tree level, or charged fermions, the effects of which arise at the one-loop level in the form of the Euler-Heisenberg correction. The latter is also induced by electrons (and other charged Standard Model fermions) through the kinetic mixing between the dark and visible photons. These effects can be neglected for sufficiently small values of the kinetic mixing parameter and of the dark gauge coupling, in the latter case nevertheless compatible with the lower bound suggested by the Weak Gravity Conjecture (WGC), as we discuss in detail in the appended Supplemental Material.

We must also take into account gravitational wave (GW) emission, which may be interpreted as vector boson annihilation into gravitons. The annihilation rate is given by $\Gamma_{\rm GW}=c_G\alpha^{10}(M_{\rm Pl}/M_{\rm PBH})^2\mu$, with $c_G\simeq8.3$ from relativistic numerical
calculations, compared with $c_G\simeq30$
in the Schwarzschild approximation
\cite{Baryakhtar:2017ngi,Siemonsen:2019ebd}. Although this does not prevent a cloud from reaching its maximum occupation number, it can deplete it after saturation on a timescale $\tau_{\rm GW}= (2\Gamma_{\rm GW}N_{\rm max})^{-1}$. In Fig.~\ref{fig:DP superradiance} we show in gray the parametric region where more than half of the cloud is depleted, which only occurs for the largest values of the DP mass and $\alpha$, close to the superradiance threshold for $\tilde{a}=10^{-2}$. We note that gravitational scattering processes have recently been shown to play a negligible role in the evolution of $\ell=0$ DP clouds \cite{Baryakhtar:2026xkb}, in contrast with the scalar case \cite{Boskovic2026}.

Finally, the formation and survival of DP clouds also
depend on their interactions with the surrounding medium,
mediated by kinetic mixing. This could potentially be more important in the case of PBHs than of stellar-mass or supermassive BHs, given that primordial clouds experience larger free electron densities than the mean galactic value. The DP field created within the cloud induces an electric field that accelerates electrons in the cloud's vicinity to high velocities. These may scatter off the DPs in the cloud through semi-Compton processes, converting them into visible photons. Synchrotron emission also occurs at a comparable rate. Even for clouds formed after recombination, the induced electric field may ionize the surrounding neutral hydrogen via the Stark effect \cite{Caputo:2021efm}.

In addition, an electron-positron plasma may be created within the DP cloud as a result of the induced Schwinger pair-creation and pair cascades \cite{Siemonsen:2022ivj}. In the Supplemental Material, we discuss the upper bounds on $\epsilon$ resulting from requiring that these processes play a negligible role in the cloud's evolution, alongside those from electron-induced DP self-interactions. In most of the parameter space, we find that these bounds are weaker than current experimental bounds, except for two small DP mass windows and for PBH masses close to the superradiance threshold with $\tilde{a}=10^{-2}$ (see Fig. \ref{fig:kinetic_mixing} in the Supplemental Material). Hence, in viable DP scenarios superradiant clouds are mostly immune to environmental effects.

\noindent\textbf{\textit{Resonant conversion in NS magnetospheres.---}} 
Let us now discuss a potential signature of PBH-DP clouds. DPs kinetically mix with ordinary photons through 
the interaction $-\epsilon F_{\mu\nu}F'^{\mu\nu}/2$. 
In the plasma surrounding a NS, resonant DP-to-photon conversion takes place on a spherical shell of radius $r_c$ where the plasma frequency matches the DP mass, $\omega_p(r_c)=\ma$, with 
$\omega_p^2=4\pi\alpha_{\rm EM}n_e/m_e$. 
We modeled the magnetosphere using a Goldreich--Julian 
density profile and a dipolar magnetic field 
\cite{GoldreichJulian1969} with constant pair
multiplicity \footnote{Pair cascade models
predict multiplicities
$\kappa\sim \mathcal{O}(10^4-10^5)$ in pulsar magnetospheres
\cite{TimokhinHarding2015,TimokhinHarding2019}.}. Considering canonical values for the NS mass and radius $M_{\rm NS}=1.4M_\odot$ 
and $R_{\rm NS}=12$ km, and neglecting angular factors 
in the fiducial estimate, we obtain
\begin{equation}
 r_c\simeq550\ {\rm km}
 \left(\frac{\kappa}{10^4}
 \frac{B_0}{10^8\ {\rm T}}
 \frac{0.1\ {\rm s}}{\tau}\right)^{1/3}
 \left(\frac{10^{-5}\ {\rm eV}}{\ma}\right)^{2/3},
 \label{eq:rc}
\end{equation}
where we considered typical values for a NS's surface magnetic field $B_0$, rotation period $\tau$ and pair multiplicity $\kappa$. We require resonant conversion to occur outside the NS but within its light cylinder,
$R_{\rm NS}<r_c<r_{\rm LC}\equiv c\tau/(2\pi)$. 

In the nonadiabatic Landau--Zener regime, for a single 
approximately normal crossing of the resonant conversion shell the conversion probability 
is given by~\cite{HardySong2023,Fortin:2019}:
\begin{equation}
 P_{\gamma'\to\gamma}\simeq
 \frac{\pi\epsilon^2\ma}
 {v_\perp|\partial_\ell\ln\omega_p^2|_{r_c}} f_{\rm pol}
 \simeq
 \frac{\pi\epsilon^2\ma r_c}{3v_\perp},
 \label{eq:conversion}
\end{equation}
where $v_\perp$ is the velocity normal to the shell
and $f_{\rm pol}\leq1$ encodes polarization and geometry. 
The second expression assumes a radial dipole density
gradient and $f_{\rm pol}=1$.

Since the DP cloud corresponds to a single 
quasi-bound state, resonant conversion in a stationary 
magnetosphere should produce a nearly monochromatic 
radio signal, with a frequency 
$\nu_{\rm obs}\simeq m_{\gamma'}/[2\pi(1+z)]$ for a PBH-NS encounter at redshift $z$. However, a misalignment angle $\chi$ between the NS magnetic and rotation axes produces a time-dependent plasma frequency, broadening the emission by $\Delta\nu/\nu\sim(2\pi r_c/c\tau)\sin\chi$ \cite{Battye:2021radio}, which for the above-mentioned reference NS parameters may yield up to $\Delta\nu/\nu\sim 0.1$.

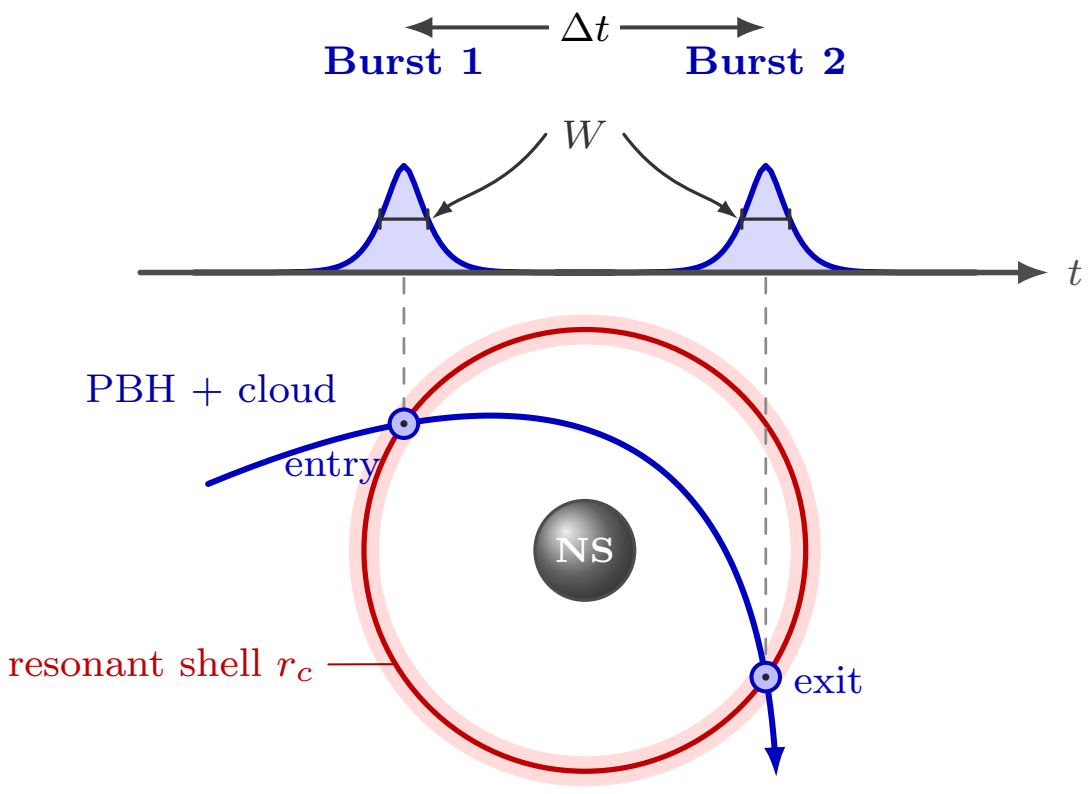
\begin{figure}[t!]
\centering
\resizebox{0.85\columnwidth}{!}{%
\begin{tikzpicture}[
    >=Latex,
    line cap=round,
    line join=round,
    every node/.style={font=\footnotesize},
    x=1cm,y=1cm
]


\def\rshell{1.55}
\def\yc{-0.85}
\def\ytop{1.10}
\def\wplot{0.20}
\def\pulseheight{0.75}

\pgfmathsetmacro{\xcross}{\rshell*cos(35)}
\pgfmathsetmacro{\yentry}{\yc+\rshell*sin(35)}
\pgfmathsetmacro{\yexit}{\yc-\rshell*sin(35)}

\pgfmathsetmacro{\halfwidth}{0.8391735*\wplot}
\pgfmathsetmacro{\yhalf}{\ytop+0.5*\pulseheight}

\coordinate (entry) at (-\xcross,\yentry);
\coordinate (exit) at (\xcross,\yexit);


\draw[red!14,line width=6pt]
    (0,\yc) circle (\rshell);

\draw[red!75!black,line width=1.05pt]
    (0,\yc) circle (\rshell);


\draw[black!45,dashed,line width=0.55pt]
    (-\xcross,\ytop-0.04) -- (entry);

\draw[black!45,dashed,line width=0.55pt]
    (\xcross,\ytop-0.04) -- (exit);


\shade[
    ball color=black!45,
    draw=black!70,
    line width=0.65pt
]
    (0,\yc) circle (0.35);

\node[
    font=\scriptsize\bfseries,
    text=white
]
    at (0,\yc) {NS};


\def\eccorbit{1.00001}
\def\orbitangle{55}

\draw[
    -{Latex[length=2.2mm,width=1.5mm]},
    blue!75!black,
    line width=1.2pt
]
    plot[
        domain=115:-105,
        samples=111,
        variable=\ang
    ]
    (
        {\rshell*cos(\ang+\orbitangle)/
        (1+\eccorbit*cos(\ang))},
        {\yc+\rshell*sin(\ang+\orbitangle)/
        (1+\eccorbit*cos(\ang))}
    );

\node[
    blue!65!black,
    anchor=south,
    inner sep=1pt
]
    at (-2.62,0.12) {PBH + cloud};


\foreach \point in {entry,exit}{

    \filldraw[
        fill=blue!26,
        draw=blue!75!black,
        line width=0.8pt
    ]
        (\point) circle (0.10);

    \fill[black!85]
        (\point) circle (0.025);
}

\node[
    anchor=north east,
    inner sep=2pt,
    text=blue!75!black
]
    at (-\xcross-0.08,\yentry-0.12) {entry};

\node[
    anchor=west,
    inner sep=2pt,
    text=blue!75!black
]
    at (\xcross+0.12,\yexit-0.02) {exit};


\node[
    red!75!black,
    anchor=east,
    inner sep=1pt
]
    at (-1.85,-1.65) {resonant shell $r_c$};

\draw[red!65!black,thin]
    (-1.80,-1.65) --
    ({\rshell*cos(211)},{\yc+\rshell*sin(211)});

\foreach \xx in {-\xcross,\xcross}{

    \begin{scope}[shift={(\xx,\ytop)}]

    \filldraw[
        fill=blue!15,
        draw=blue!75!black,
        line width=1.10pt
    ]
        (-1.48,0)
        -- plot[domain=-1.48:1.48,samples=81]
        (
            \x,
            {\pulseheight*
            (1+2*abs(\x)/\wplot)*
            exp(-2*abs(\x)/\wplot)}
        )
        -- (1.48,0) -- cycle;

    \end{scope}
}


\draw[
    -{Latex[length=2.2mm]},
    black!70,
    line width=1.10pt
]
    (-3.12,\ytop) -- (3.26,\ytop)
    node[anchor=west] {$t$};


\node[
    anchor=south,
    text=blue!70!black,
    font=\footnotesize\bfseries
]
    at (-\xcross,2.38) {Burst 1};

\node[
    anchor=south,
    text=blue!70!black,
    font=\footnotesize\bfseries
]
    at (\xcross,2.38) {Burst 2};


\draw[
    {Latex[length=2mm]}-{Latex[length=2mm]},
    black!75,
    line width=0.8pt
]
    (-\xcross,2.82) -- (\xcross,2.82);

\node[
    fill=white,
    inner sep=2pt,
    font=\footnotesize
]
    at (0,2.82) {$\Delta t$};


\foreach \xx in {-\xcross,\xcross}{

    \draw[black!80,line width=0.65pt]
        ({\xx-\halfwidth},\yhalf)
        --
        ({\xx+\halfwidth},\yhalf);

    \draw[black!80,line width=0.65pt]
        ({\xx-\halfwidth},{\yhalf-0.065})
        --
        ({\xx-\halfwidth},{\yhalf+0.065});

    \draw[black!80,line width=0.65pt]
        ({\xx+\halfwidth},{\yhalf-0.065})
        --
        ({\xx+\halfwidth},{\yhalf+0.065});
}


\node[
    text=black!80,
    inner sep=3pt
]
    (widthlabel) at (0,2.07) {$W$};

\draw[
    -{Latex[length=1.5mm,width=1.0mm]},
    black!80,
    line width=0.65pt
]
    (widthlabel.west)
    .. controls (-0.55,1.70) and (-0.85,1.65) ..
    ({-\xcross+\halfwidth+0.025},\yhalf);

\draw[
    -{Latex[length=1.5mm,width=1.0mm]},
    black!80,
    line width=0.65pt
]
    (widthlabel.east)
    .. controls (0.55,1.70) and (0.85,1.65) ..
    ({\xcross-\halfwidth-0.025},\yhalf);

\end{tikzpicture}
}%
\caption{%
Schematic illustration of a DURB produced when a PBH-bound
DP cloud crosses the resonant conversion shell
of a NS along a hyperbolic trajectory.
Radio pulses are generated at entry and exit, with intrinsic
durations $W\ll\Delta t$, where $\Delta t$ is the pulse
separation (not to scale).
}
\label{fig:geometry}
\end{figure}

For DPs in the mass range $m_{\gamma'}\sim 10-100\ \mu$eV, this leads to radio bursts in the $\sim 1-10$ GHz range. Since in this case the superradiant cloud is much smaller than the resonant shell, $\Rstar\ll r_c$, a crossing may be approximated locally by the motion of the cloud through a planar conversion surface. For a generic PBH trajectory, this occurs twice
as the PBH enters and exits the resonant shell, leading to double radio bursts, as illustrated in Fig.~\ref{fig:geometry}. 

In the NS frame, the PBH velocity is approximately 
$v_c=(v_0^2+2GM_{\rm NS}/r_c)^{1/2}$, $v_0$ denoting the velocity away from the NS. In the above-mentioned DP mass range, we find {$v_c\sim 0.03c-0.2c$, much larger than the typical galactic velocities, and hence largely independent of the PBH velocity distribution. 
The characteristic time separation between the radio bursts is then set by the gravitational time scale of the PBH-NS scattering process, $\Delta t\sim r_c/v_c$ in the source frame, yielding: 
\begin{align}
 \Delta t_{\rm obs}
 \sim 20\,{\rm ms}\,(1+z)
 \left({10^{-5}\,{\rm eV}\over m_{\gamma'}}\right)\sim 50\,{\rm ms}
 \left(\frac{1\ {\rm GHz}}{\nu_{\rm obs}}\right).
 \label{eq:times}
\end{align}

The intrinsic duration of each pulse is instead determined
by the size of the DP cloud. As follows from the luminosity profile derived below, its full width at half
maximum is approximately $2\Rstar/v_c$, yielding
\begin{align}
 W_{\rm int}
 &\sim 4.0\,\mu{\rm s}\,(1+z)
 \left(\frac{10^{-5}\,{\rm eV}}{m_{\gamma'}}\right)^{7/3}
 \left(\frac{10^{22}\,{\rm kg}}{M_{\rm PBH}}\right).
 \label{eq:width}
\end{align}
The two pulses are therefore generically much shorter
than their temporal separation, giving rise to DURBs. However, the observed pulse duration may be broadened
by scattering, dispersion, propagation through the plasma
surrounding the NS and finite instrumental time resolution.

Integrating the cloud density over the local conversion
plane at a distance $|s|=v_\perp|t-t_c|$ from the cloud
center, where $t_c$ denotes the crossing time of the
cloud center, yields the luminosity profile
\begin{equation}
 L_\gamma(t)\simeq L_\gamma^{\rm peak}
 e^{-2|s|/\Rstar}\left(1+\frac{2|s|}{\Rstar}\right),
 \label{eq:lum}
\end{equation}
where $L_\gamma^{\rm peak}\simeq
M_{\rm cl}v_\perp P_{\gamma'\to\gamma}/(2\Rstar)$.
Integrating over time gives the emitted radio energy
per burst, $E_\gamma\simeq M_{\rm cl}P_{\gamma'\to\gamma}$.
Assuming approximately isotropic emission, the observed
spectral fluence per burst at luminosity distance $D_L$
over an effective observed bandwidth $\Delta\nu_{\rm obs}$ is \footnote{This expression should be interpreted as an
angle-averaged estimate, since refraction in
the NS magnetosphere and the geometry of the
encounter may potentially lead to anisotropic emission and different observed fluences for the two pulses.}
\begin{equation}
 \mathcal F_\nu\simeq
 \frac{(1+z)E_\gamma}{4\pi D_L^2\Delta\nu_{\rm obs}}
 =\frac{(1+z)2\Rstar L_\gamma^{\rm peak}}
 {4\pi D_L^2\Delta\nu_{\rm obs}v_\perp}.
 \label{eq:fluence}
\end{equation}

For $v_\perp\sim v_c\gg v_0$, we therefore obtain the scalings
$L_\gamma^{\rm peak}\propto\epsilon^2\Delta\spin\,
\mpbh^3\ma^{10/3}(\kappa B_0/\tau)^{1/3}$ and
$E_\gamma\propto\epsilon^2\Delta\spin\,
\mpbh^2\ma(\kappa B_0/\tau)^{1/2}$, where $\Delta\tilde a=\tilde a-\tilde a_c$.
For illustration, taking $\mpbh=10^{22}$ kg,
$\spin=0.01$, $\ma=10^{-5}$ eV and
$\epsilon=3\times10^{-9}$ (saturating the experimental upper bound~\cite{Caputo:2021eaa,Betz:2013CROWS,Chluba:2024DP,Arsenadze:2024DP}),
we obtain
$L_\gamma^{\rm peak}\simeq3\times10^{37}\ {\rm erg\,s^{-1}}$
and
$E_\gamma\simeq10^{32}$ erg.
The extremely short intrinsic duration of the individual 
pulses thus allows DURBs to exhibit large peak luminosities despite relatively modest emitted energies, compared to typical fast radio bursts, with only a very small fraction of the cloud converted in each burst. We note that, at such luminosities, the plasma in the NS
magnetosphere may respond nonlinearly, potentially
modifying the conversion efficiency. We leave the
investigation of such effects for future work.

\noindent\textbf{\textit{Event rates and observational prospects.---}} 
Let us start by considering a NS in the local solar neighborhood, where the dark matter density is $\rho_\odot=0.4\ {\rm GeV\,cm^{-3}}$ and the typical relative velocity is $v_0\simeq220\ {\rm km\,s^{-1}}$. This gives for the crossing rate 
per NS~\cite{Branco:2026mpt}:
\begin{equation}
 \Gamma_{\rm DURB,\odot}^{\rm NS}=
 \frac{f_{\rm PBH}\rho_\odot}{\mpbh}\pi r_c^2v_0
 \left(1+\frac{2GM_{\rm NS}}{r_cv_0^2}\right),
 \label{eq:localrate}
\end{equation}
In the strong focusing limit, this 
rate is linear in $r_c$. We may then write the total event rate in a typical galaxy as $\Gamma_{\rm DURB}^{\rm gal}=
\mathcal{B}_{\rm gal} N_{\rm NS}^{\rm gal}\Gamma_{\rm DURB,\odot}^{\rm NS}$, where the factor $\mathcal{B}_{\rm gal}$ encodes the enhanced rate for an average galactic NS with respect to the solar neighborhood.
For representative Navarro--Frenk--White (NFW)
dark matter halos and Dehnen NS profiles, we find $\mathcal{B}_{\rm gal}=\mathcal{O}(10-100)$, depending on the central NS concentration, as detailed in the Supplemental Material \footnote{Note that the uncertainty in $\mathcal{B}_{\rm gal}$ may also reflect the distribution of the NS magnetospheric properties (period, magnetic field and pair multiplicity) around the reference values considered.}. Additional enhancements may
arise from e.g.~central dark matter density spikes, although conservatively we do not consider them in our analysis.

Adopting a cosmological NS density 
$n_{\rm NS}^{\rm cos}\simeq1.2\times10^7\ {\rm Mpc^{-3}}$, 
consistent with $\sim 10^9$ NSs per 
Milky-Way-like galaxy and a density of galaxies  
$\sim 10^{-2}\ {\rm Mpc^{-3}}$ 
\cite{Sartore:2010,Blanton:2001}, the total expected DURB rate within a luminosity distance $D_L$ is, at low redshift, given by:
\begin{align}
 \Gamma_{\rm DURB}&\simeq
 0.05\ {\rm yr}^{-1}
 \left(\frac{\mathcal{B}_{\rm gal}}{100}\right)
 \left(\frac{f_{\rm PBH}}{0.007}\right)\nonumber\\
 &\quad\times
 \left(\frac{10^{22}\ {\rm kg}}{\mpbh}\right)
 \left(\frac{r_c}{550\ {\rm km}}\right)
 \left(\frac{D_L}{60\ {\rm Mpc}}\right)^3~,
 \label{eq:totalrate}
\end{align}
where the reference value for $f_{\rm PBH}$ saturates the upper bound for the reference PBH mass. This shows that DURBs are relatively rare events, although a reasonable number may still be expected at low redshift \footnote{Note that in the parametric range of interest, the tidal disruption radius $r_{\rm tidal}\sim R_\star(2M_{\rm NS}/M_{\rm PBH})^{1/3}$ is roughly an order of magnitude below the resonant conversion shell radius, and also smaller than the typical periapsis distance, so that PBH-NS encounters leading to DURBs are generically non-disruptive events for the DP clouds.}.

To estimate the spectral fluence sensitivity required to
detect the individual bursts in a DURB, we use the radiometer equation
\cite{Tian2025},
\begin{equation}
 \mathcal{F}_{\nu,\min}
 =
 \frac{(\mathrm{S/N})_{\min}\,
 \mathrm{SEFD}(\nu_{\rm obs})}
 {\sqrt{n_{\rm pol}\Delta\nu_{\rm eff}}}
 \sqrt{W_{\rm obs}},
 \label{eq:fluence_sensitivity}
\end{equation}
where SEFD denotes the system equivalent flux density,
$(S/N)_{\rm min}=5$ is the minimum signal-to-noise
ratio, $n_{\rm pol}=2$ is the number of recorded
polarizations, and $\Delta\nu_{\rm eff}$ is the effective
bandwidth given by the overlap between the signal and
receiver frequency bands.
We consider a fiducial value
$\Delta\nu_{\rm obs}/\nu_{\rm obs}=0.1$ and assume that individual pulses can be resolved, $W_{\rm obs}\simeq W_{\rm int}$.

In Fig. \ref{fig:fluence_SKA} we show the maximum spectral fluence compatible with an all-sky event rate of 0.05 $\mathrm{yr}^{-1}$, for a representative PBH mass $M_{\rm PBH}=10^{22}\,\mathrm{kg}$
and the two limiting values of its spin. We take $f_{\rm PBH}$ to saturate its observational
upper bound and $\epsilon$ to saturate the most
restrictive of the experimental and cloud-survival
upper limits. We compare this to the expected reach of the SKA observatory in the GHz-frequency range (including its planned extension) \cite{Tian2025,Braun2024SKA}, showing that DURBs may potentially be detectable within astrophysical uncertainties, at least for an average PBH spin not far from $10^{-2}$. 

These estimates may, on the one hand, seem somewhat optimistic, given that we have neglected propagation losses and assumed that non-linear plasma effects are compatible with the computed DURB luminosities. They would also require dedicated searches with high time resolution and all-sky coverage. On the other hand, the DURB rate may be significantly larger than our conservative estimates, if the above-mentioned microlensing event candidates can be attributed to sub-planetary mass PBHs, and/or the PBH and NS populations in galactic centers
are larger than we estimated.

\begin{figure}[t!]
    \centering
    \includegraphics[width=0.9\columnwidth]{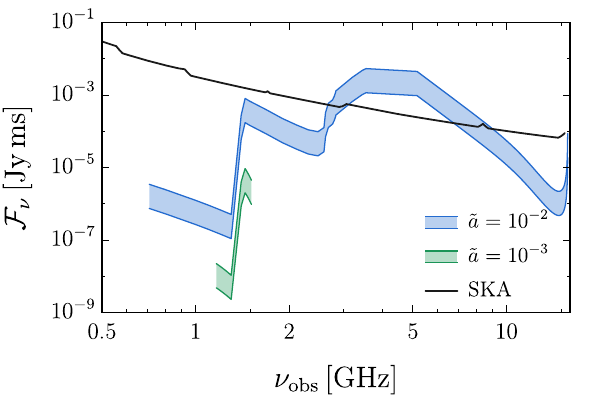}
    \caption{%
    Maximum spectral fluence per burst as a function of the observed
frequency for $M_{\rm PBH}=10^{22}\,\mathrm{kg}$ and an
event rate of $0.05\,\mathrm{yr}^{-1}$, with
$\tilde a=10^{-2}$ (blue) and $10^{-3}$ (green).
The shaded bands span galactic enhancement factors
$10\leq\mathcal B_{\rm gal}\leq100$.
The PBH dark matter fraction $f_{\rm PBH}$ saturates
its observational upper bound, while the kinetic mixing
$\epsilon$ saturates the most restrictive experimental
or cloud-survival bound.
The black line shows the SKA sensitivity.}
    \label{fig:fluence_SKA}
\end{figure}

We have thus shown that DP clouds can efficiently grow around PBHs with sub-percent level spins, surviving to the present day to produce a novel type of rare radio transient. Albeit less bright than most detected fast radio bursts, DURBs may potentially be within the reach of radio telescopes in the near future, complementing ongoing searches for both light DPs, through light-shining-through-walls experiments, and sub-planetary mass PBHs, via gravitational microlensing surveys. This is thus a prime example of how bringing two new physics candidates together may enhance their discovery potential.

\section*{Acknowledgments}
We thank Constan\c ca Provid\^encia, Sonia Antón and Michael Kramer for useful discussions on topics related to this work. NPB is supported by the FCT doctoral fellowship PRT/BD/154617/2022. This work was partially supported by national funds through FCT - Funda\c c\~ao para a Ci\^encia e Tecnologia, I.P., through the research project with DOI identifier 10.54499/UID/04564/2025.

\nocite{DeLuca2019,TimokhinHarding2015,TimokhinHarding2019}
\bibliography{mybibfile}

\clearpage

\setcounter{equation}{0}
\renewcommand{\theequation}{S.\arabic{equation}}
\renewcommand{\theHequation}{S.\arabic{equation}}

\onecolumngrid
\section{SUPPLEMENTAL MATERIAL}
\twocolumngrid

\section*{I. DP self-interactions}

Quartic self-interactions have been shown to quench the growth of superradiant clouds for massive scalars, with Bose-enhanced scattering processes resulting in ionization and partial reabsorption of the cloud by the black hole~\cite{Baryakhtar:2020self,Omiya:2022self}. No analogous study has been performed for massive vector fields (although \cite{Baryakhtar:2026xkb} have analyzed similar processes for gravitational self-interactions), and so here we briefly discuss the conditions under which self-interactions may be neglected in this case.

While U(1) gauge fields do not interact with each other at tree-level, quartic self-interactions are radiatively induced by the particles charged under the gauge symmetry. For DPs kinetically mixed with ordinary photons, we must consider the loop effects induced by electrons
as well as by any particles charged under the dark
$U(1)$ gauge symmetry. For concreteness, we consider a ``dark electron'' of mass $m_{e'}$, although our discussion may be extended to other types of dark-charged matter fields.

For energies below the fermion masses, these can be integrated out to yield a self-interaction Lagrangian density of the Euler--Heisenberg
form~\cite{HeisenbergEuler1936,Fortin:2019}:
\begin{equation}
\begin{aligned}
\Delta\mathcal L_{\rm EH}
=\mathcal{C}_4\Bigl[
&(F'_{\mu\nu}F'^{\mu\nu})^2+\frac74(F'_{\mu\nu}\widetilde F'^{\mu\nu})^2
\Bigr]~,
\end{aligned}
\label{eq:eh}
\end{equation}
where
\begin{equation}
\mathcal C_4\equiv
{1\over 90}\left(\frac{\alpha_D^2}{m_{e'}^4}
+\frac{\epsilon^4\alpha_{\rm EM}^2}{m_e^4}\right)~,
\label{eq:c4_total}
\end{equation}
with $\alpha_{EM}$ and $\alpha_D$ denoting the fine structure constants in the visible and dark sectors, respectively. We may envisage scenarios with $m_{e'}\gg m_{\gamma'}$, if e.g.~the U(1) gauge symmetry is spontaneously broken by a Higgs-like mechanism and the gauge coupling is much smaller than the fermion Yukawa coupling. Since the WGC~\cite{ArkaniHamed:2006WGC} only requires $\alpha_D\gtrsim (m_{e'}/M_{\rm Pl})^2$ or
equivalently $\alpha_D^2/m_{e'}^4\gtrsim M_{\rm Pl}^{-4}$, we may then focus on scenarios where the dark electron's contribution is sub-dominant, even given the stringent upper bounds on $\epsilon$ in the DP mass range of interest to our work (see Fig. \ref{fig:kinetic_mixing} below).

Defining $\mathcal I_1=F'_{\rho\sigma}F'^{\rho\sigma}$
and $\mathcal I_2=F'_{\rho\sigma}\widetilde F'^{\rho\sigma}$, we may write the DP's equation of motion as: 
\begin{multline}
\nabla_\mu F'^{\mu\nu}+\mav^2 A'^\nu
=\mathcal{C}_4\nabla_\mu\left[
8\mathcal I_1 F'^{\mu\nu}
+14\mathcal I_2
\widetilde F'^{\mu\nu}\right].
\label{eq:procaeh}
\end{multline}

In the non-relativistic limit relevant to our analysis, we may write the vector field components in the form:
\begin{equation}
\begin{aligned}
A'_i(t,\bm x)
=\frac{1}{\sqrt{2\mav}}\Bigl[
&\Psi_i(t,\bm x)e^{-i\mav t}+\Psi_i^*(t,\bm x)e^{+i\mav t}\Bigr],
\end{aligned}
\end{equation}
where $\partial_t\Psi_i\ll m_{\gamma'}\Psi_i$ for $\alpha\ll1$. This allows us to keep only the leading terms in the non-relativistic regime. We may also take the large radius limit of the PBH metric, given that the cloud's wavefunction has support at distances $\sim (\alpha m_{\gamma'})^{-1}
\gg M_{\rm PBH}/M_{\rm Pl}^2$. We then find that the non-relativistic vector wavefunction $\Psi_i$ satisfies a Gross-Pitaevskii equation of the form:
\begin{equation}
\begin{aligned}
\left(i\partial_t+\frac{\nabla^2}{2\mav}
+\frac{\alpha}{r}\right)\Psi_i
={}&-4\mathcal{C}_4\mav^2\left(2n\Psi_i+s\Psi_i^*\right),
\end{aligned}
\label{eq:gp}
\end{equation}
where $\Phi_N\simeq-\alpha/(\mav r)$ is the leading PBH gravitational potential and we have defined $n=\Psi^\dagger\cdot\Psi$ and $s=\Psi\cdot\Psi$. The latter vanishes for the leading superradiant
mode, yielding an attractive self-interaction term of the form $-g|\Psi|^2\Psi_i$, analogously to e.g.~axion-like fields, with $g=8\mathcal{C}_4\mav^2$.

Non-linear self-interaction effects become more pronounced as a superradiant cloud grows and its density $n$ increases, quenching the growth once the non-linear term becomes comparable to the PBH gravitational potential. Hence, a full growth of the cloud is only possible for $g|\Psi|^2\lesssim \alpha/R_\star\sim \alpha^2\mav$. Recalling that $|\Psi|^2\sim N_{\rm max}/R_\star^3$ up to numerical factors, this yields an upper bound on the kinetic mixing parameter given by:
\begin{equation}
\epsilon\lesssim \left[\alpha(\tilde{a}-\tilde{a}_c)\right]^{-1/4} \alpha_{EM}^{-1/2}\left(M_{\rm Pl}\over M_{\rm PBH}\right)^{1/2}\left({m_e\over \mav}\right)~.
\label{epsilon_bound_self_int}
\end{equation}

As shown in Fig.~\ref{fig:kinetic_mixing}, this is always less stringent than experimental bounds in the relevant DP mass range.

If the DP acquires its mass through spontaneous
symmetry breaking, additional self-interactions arise
from the exchange of the dark Higgs boson
\cite{East:2022Higgs}.
Considering an Abelian Higgs model with gauge coupling
$g_D$, scalar self-coupling $\lambda_D$ and vacuum
expectation value $v_D$, the vector and scalar masses are
given by
\begin{equation}
    m_{\gamma'}=g_Dv_D,
    \qquad
    m_{h'}^2=2\lambda_Dv_D^2.
\end{equation}
In the unitary gauge, the interaction between the
dark Higgs excitation $h_D'$ and the vector field
contains the terms
\begin{equation}
    \mathcal{L}_{\rm int}
    =g_Dm_{\gamma'}h_D' A'_\mu A'^\mu
    +\frac{g_D^2}{2}h_D'^2 A'_\mu A'^\mu.
\end{equation}
For $m_{h'}\gg m_{\gamma'}$, integrating out the dark Higgs at tree level yields the leading effective interaction
\begin{equation}
    \Delta\mathcal{L}_{h}
    \simeq
    \frac{g_D^2m_{\gamma'}^2}{2m_{h'}^2}
    (A'_\mu A'^\mu)^2.
\end{equation}
Using the non-relativistic decomposition introduced above, the corresponding time-averaged interaction Hamiltonian
density is
\begin{equation}
    \mathcal{H}_{h}
    =-\frac{g_D^2}{2m_{h'}^2}
    \left(n^2+\frac{|s|^2}{2}\right).
\end{equation}
Since for the dominant superradiant vector mode, $s=0$, the Higgs-mediated contribution to the
Gross--Pitaevskii equation is $-g_D^2n\Psi_i/m_{h'}^2$.
Requiring the associated nonlinear energy shift at the
center of a fully grown cloud to be smaller than
the characteristic gravitational binding energy scale gives
\begin{equation}
    \frac{g_D^2}{m_{h'}^2}
    \frac{N_{\max}}{\pi R_\star^3}
    \lesssim \alpha^2m_{\gamma'}~,
\end{equation}
which yields an upper bound on the dark fine structure constant:
\begin{equation}
    \alpha_D\lesssim
    {1\over 2}\sqrt{\lambda_D\over 2\pi}\alpha^{-3/2}\Delta\tilde{a}^{-1/2} {m_{\gamma'}\over M_{\rm Pl}}
    \label{eq:higgs_lambda_bound}
\end{equation}
For instance, for $M_{\rm PBH}=10^{22}$ kg,
$m_{\gamma'}=10^{-5}$ eV and $\tilde a=10^{-2}$,
we obtain $\alpha_D\lesssim 10^{-28}\sqrt{\lambda_D}$. DP superradiance thus requires an extremely small
gauge coupling, which could potentially be in tension with the WGC. However, assuming that the latter applies to the dark Higgs scalar, $\alpha_D\gtrsim(m_{h'}/M_{\rm Pl})^2$, we find that:
\begin{equation}
    \alpha_D\gtrsim
  \sqrt{\lambda_D\over 2\pi}{m_{\gamma'}\over M_{\rm Pl}}~.
    \label{eq:higgs_WGC_bound}
\end{equation}
This is always much smaller than the upper bound in \eqref{eq:higgs_lambda_bound}, yielding e.g.~$\alpha_D\gtrsim 10^{-34}$ for the parameters above.

We should note, in addition, that the effects of self-interactions in quenching the growth of superradiant clouds are suppressed for DPs relative to the scalar case. This was recently shown in \cite{Baryakhtar:2026xkb} for gravitational scattering processes, but we expect it to apply to generic quartic self-interactions. The main aspect is that the leading superradiant quasi-bound state for DPs has $\ell=0$, while in the scalar case it is characterized by $\ell=1$. This implies that gravitational scattering cannot
source a vector perturbation with simultaneously
vanishing orbital and total angular momentum. The leading absorptive scattering process, corresponding to annihilation of bosons in the superradiant cloud, is consequently
suppressed by two additional powers of $\alpha$
relative to the scalar case.

\begin{figure}[t!]
    \centering
\includegraphics[width=\columnwidth]
    {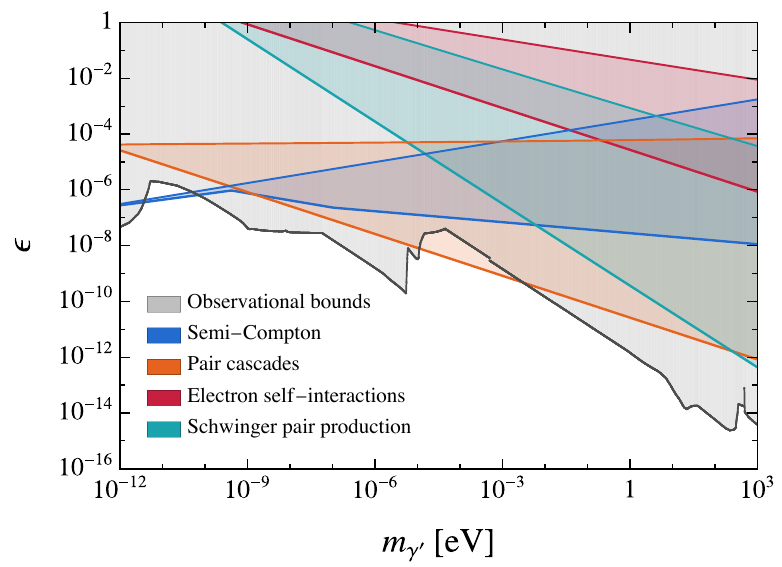}
    \caption{%
    Theoretical and experimental constraints on the kinetic mixing parameter $\epsilon$
    as a function of the DP mass.
    The gray-shaded region includes the state-of-the-art experimental bounds on non-dark matter DPs from \cite{Caputo:2021eaa,Betz:2012LSW,Betz:2013CROWS,Kalia:2025DarkSRF,McCarthy:2024DP,Chluba:2024DP,Arsenadze:2024DP,Vinyoles:2015DP,Li:2023DP,Dolan:2023DP,An:2020DP,OHare:AxionLimits}.
    The colored bands span the minimum and maximum
    upper limits on $\epsilon$ associated with semi-Compton
    scattering, pair cascades, electron-induced self-interactions
    and spontaneous Schwinger pair production, obtained
    by varying the PBH mass within the superradiant cloud
    formation region of Fig.~\ref{fig:DP superradiance}
    at each fixed DP mass, for $\tilde a=10^{-2}$.}
    \label{fig:kinetic_mixing}
\end{figure}

\section*{II. Survival of DP clouds}

In addition to the self-interactions discussed
above and GW emission, superradiant DP clouds may be depleted by interactions with the surrounding medium, through the kinetic mixing of the dark and ordinary photons. Here we discuss the conditions under which
these processes can be neglected and derive
the corresponding upper bounds on the kinetic
mixing parameter. The experimental constraints shown in
Fig.~\ref{fig:kinetic_mixing} are obtained by
taking the most restrictive upper bound at
each DP mass from laboratory searches, tests
of Coulomb's law, stellar cooling and cosmological observations.
We restrict our analysis to bounds that do not require DPs to constitute a significant fraction of the dark matter \cite{Caputo:2021eaa,Betz:2012LSW,Betz:2013CROWS,Kalia:2025DarkSRF,McCarthy:2024DP,Chluba:2024DP,Arsenadze:2024DP,Vinyoles:2015DP,Li:2023DP,Dolan:2023DP,An:2020DP,OHare:AxionLimits}.

\subsection*{Semi-Compton scattering and synchrotron emission}

DP clouds may dissipate energy through interactions
with ambient charged particles, in particular through
semi-Compton scattering,
$\gamma'+e^-\rightarrow\gamma+e^-$,
and synchrotron emission
\cite{Caputo:2021efm,Siemonsen:2022ivj}.

For the dominant circularly polarized vector mode,
the amplitude of the dark electric field is
approximately given by
\begin{equation}
    E'(r)\simeq\sqrt{\rho_{\rm cl}(r)}
    =
    \left(
    \frac{m_{\gamma'}N}{\pi R_\star^3}
    \right)^{1/2}
    e^{-r/R_\star},
    \label{eq:dark_electric_field}
\end{equation}
where $N$ denotes the instantaneous occupation
number of the cloud.
In the absence of significant plasma screening,
the corresponding electric field acting on
Standard Model charged particles is
$E_{\rm ind}\simeq\epsilon E'$.

Electrons accelerated by this oscillating field
acquire a characteristic momentum
$p_e\sim e\epsilon E'/m_{\gamma'}$, yielding
\begin{equation}
    \gamma_e^2(r)-1\simeq
    \frac{e^2\epsilon^2\rho_{\rm cl}(r)}
    {m_e^2m_{\gamma'}^2},
    \label{eq:electron_boost}
\end{equation}
where $e=\sqrt{4\pi\alpha_{\rm EM}}$.
In the Thomson regime, the energy loss per unit
volume associated with semi-Compton scattering
can be estimated as~\cite{Caputo:2021efm}
\begin{equation}
    \frac{dP_{\rm sC}}{dV}
    \simeq
    \frac{4}{3}(\gamma_e^2-1)
    \epsilon^2\sigma_T n_e\rho_{\rm cl},
    \label{eq:semicompton_power}
\end{equation}
where $\sigma_T=8\pi\alpha_{\rm EM}^2/(3m_e^2)$
is the Thomson cross section and $n_e$ is the
ambient electron number density.
Synchrotron emission by the accelerated electrons
may yield a comparable energy loss rate
\cite{Caputo:2021efm}. Since the corresponding luminosity scales as
$N^2$, while the power injected through
superradiance scales as $N$, these processes
could saturate the DP cloud growth before reaching its maximum occupation number $N_{\rm max}$. This may occur if the free electron density at the characteristic cloud formation time $t_{\rm sat}\simeq\ln N_{\max}/\Gamma_{\rm SR}$ is sufficiently large. Given that the electric field induced by the DP cloud may itself ionize the surrounding neutral Hydrogen through the Stark effect \cite{Caputo:2021efm} even if the DP cloud forms after recombination, we consider a fully ionized baryonic medium, with:
\begin{equation}
    n_e^{\rm cos}(t)=n_{\rm eq}
    \begin{cases}
    (t/t_{\rm eq})^{-3/2},
    & t<t_{\rm eq},\\[3pt]
    (t/t_{\rm eq})^{-2},
    & t\geq t_{\rm eq},
    \end{cases}
    \label{eq:cos_electron_density}
\end{equation}
where $n_{\rm eq}\simeq9\times10^3\,{\rm cm}^{-3}$
and $t_{\rm eq}\simeq5.1\times10^{4}\,{\rm yrs}$
denote the electron density and cosmic time
at matter-radiation equality, respectively.

In addition, we must take into account that some DP clouds form at late times, within galactic environments. Even for some early-forming DP clouds, the average galactic free electron density, for which we adopt the value $n_e^{\rm gal}\simeq 0.03\ \mathrm{cm}^{-3}$, may exceed the cosmological value at the time of formation, and therefore lead to a late-time depletion of the clouds. To account for this, we consider the maximum electron density experienced by a DP cloud, $n_e^{\rm eff}=\max\left[n_e^{\rm cos}(t_{\rm sat}), n_e^{\rm gal}\right]$ to evaluate the effects of semi-Compton scattering processes. We then obtain an upper bound:
\begin{equation}
    \epsilon\lesssim\epsilon_{\rm sC}
    \equiv
    \left(
    \frac{9\alpha m_e^4m_{\gamma'}}
    {4\pi\alpha_{\rm EM}^3M_{\rm Pl}^2
    n_e^{\rm eff}}
    \right)^{1/4}.
    \label{eq:semicompton_bound}
\end{equation}
In Fig.~\ref{fig:kinetic_mixing} we show the range of $\epsilon_{\rm sC}$ obtained for each value of $m_{\gamma'}$ and the range of PBH masses leading to full growth of the DP clouds. As one can see, experimental upper bounds are always more stringent than the upper bound from semi-Compton scattering (and comparable synchrotron emission), except for the lowest DP masses in the range $\sim 10^{-12}-10^{-10}$ eV.

\subsection*{Schwinger pair production}

Another potentially important source of electromagnetic
dissipation is the spontaneous production of
electron--positron pairs by the electric field
induced through kinetic mixing
\cite{Siemonsen:2022ivj}.

In the locally constant field approximation,
the Schwinger pair production rate per unit
volume in the subcritical regime is given,
to leading order, by
\begin{equation}
    w_{\rm Sch}\simeq
    \frac{(eE_{\rm ind})^2}{4\pi^3}
    \exp\left(-\frac{\pi m_e^2}{eE_{\rm ind}}\right).
\end{equation}
For the hydrogenic cloud profile considered
here, we define
\begin{equation}
    b(r)\equiv
    \frac{e\epsilon E'(r)}{m_e^2}
    =b_0e^{-r/R_\star},
\end{equation}
where, for a fully grown cloud,
\begin{equation}
    b_0=
    \frac{e\epsilon}{m_e^2}
    \left(
    \frac{m_{\gamma'}N_{\max}}{\pi R_\star^3}
    \right)^{1/2}.
    \label{eq:schwinger_b0}
\end{equation}
Evaluating the exponential suppression at the
maximum field amplitude and integrating over
the cloud volume yields an upper estimate of
the total pair production rate,
\begin{equation}
    \dot N_{e^+e^-}\lesssim
    \frac{m_e^4b_0^2R_\star^3}{4\pi^2}
    \exp\left(-\frac{\pi}{b_0}\right).
\end{equation}
We conservatively require that fewer than one
pair be produced over the age of the Universe,
assuming that the cloud maintains its maximum
occupation number throughout this period.
Defining
$\mathcal{A}=m_e^4R_\star^3t_0/(4\pi^2)$,
this condition is satisfied for
\begin{equation}
    b_0\lesssim
    \frac{\pi}
    {2W_0\left(\pi\sqrt{\mathcal{A}}/2\right)},
\end{equation}
where $W_0$ denotes the principal branch of the
Lambert $W$ function.
The corresponding upper bound on the kinetic
mixing parameter is thus
\begin{equation}
    \epsilon_{\rm Sch}=
    \frac{m_e^2}{e}
    \left(
    \frac{\pi R_\star^3}{m_{\gamma'}N_{\max}}
    \right)^{1/2}
    \frac{\pi}
    {2W_0\left(\pi\sqrt{\mathcal{A}}/2\right)}.
    \label{eq:schwinger_bound}
\end{equation}
As shown in Fig.~\ref{fig:kinetic_mixing}, this is always above the experimental upper bounds.

\subsection*{Pair cascades}

Even when spontaneous Schwinger pair production
is negligible, high-energy photons emitted by
electrons accelerated in the oscillating electric
field may trigger electron--positron pair cascades
\cite{Siemonsen:2022ivj}.

In the relativistic regime, the characteristic
energy of synchrotron photons is $\omega_{\rm syn}\sim\gamma_e^3m_{\gamma'}$.
Using Eq.~\eqref{eq:electron_boost} at the center
of a fully grown cloud, we obtain
\begin{equation}
    \gamma_e\simeq
    2\sqrt{\alpha_{\rm EM}}\,\epsilon\,
    \alpha^{5/2}
    \sqrt{\Delta\tilde a}
    \frac{M_{\rm Pl}}{m_e}.
    \label{eq:gamma_e_max}
\end{equation}
Requiring the characteristic synchrotron photon
energy to reach the electron mass scale,
$\omega_{\rm syn}\gtrsim m_e$, yields the
approximate threshold
\begin{equation}
    \epsilon_{\rm syn}=
    \frac{1}
    {2\sqrt{\alpha_{\rm EM}}\,
    \alpha^{5/2}\sqrt{\Delta\tilde a}}
    \frac{m_e}{M_{\rm Pl}}
    \left(\frac{m_e}{m_{\gamma'}}\right)^{1/3}.
    \label{eq:synchrotron_bound}
\end{equation}
In addition, pair production by energetic photons
in the background electric field must be
sufficiently efficient for a cascade to develop
before the photons escape the cloud.

Following the parametric estimates of
Ref.~\cite{Siemonsen:2022ivj}, the exponential
suppression of photon-assisted pair production
becomes inefficient for
\begin{equation}
    (e\epsilon E'_0)^4
    \gtrsim 2m_e^6m_{\gamma'}^2,
\end{equation}
where $E'_0$ denotes the central dark electric
field amplitude.
Here we adopt an order-of-magnitude criterion,
neglecting the logarithmic dependence associated
with the photon escape time. Using the central field amplitude at saturation,
we obtain the corresponding kinetic mixing
threshold
\begin{equation}
    \epsilon_{\rm pc}=
    \left[
    \frac{m_e^6}
    {8\alpha_{\rm EM}^2\alpha^{10}
    M_{\rm Pl}^4m_{\gamma'}^2
    (\Delta\tilde a)^2}
    \right]^{1/4}.
    \label{eq:pair_cascade_bound}
\end{equation}
Since both conditions must be satisfied for
efficient cascade production in this approximation,
we adopt the following upper bound on the
kinetic mixing parameter:
\begin{equation}
    \epsilon\lesssim\epsilon_{\rm cas}
    \equiv\max\left[
    \epsilon_{\rm syn},\epsilon_{\rm pc}
    \right].
    \label{eq:pair_cascade_combined}
\end{equation}
As shown in Fig.~\ref{fig:kinetic_mixing}, this may be more stringent than observational bounds for DP masses in the range $10^{-5}-10^{-3}$ eV, albeit only for the largest values of the PBH mass close to the superradiance threshold. This is taken into account in our determination of the maximum spectral fluence expected for DURBs.

We note that our estimate neglects radiation
reaction, which may limit the energy acquired
by electrons in the rotating electric field
and consequently reduce the characteristic
energy of synchrotron photons. Our estimate
of the onset of pair cascades may thus be
conservative.

Throughout our analysis, we neglect collective
plasma dissipation in the absence of efficient
pair cascades, assuming that ambient charged
particles do not accumulate sufficiently
within the cloud to establish the highly
conducting regime investigated in
Ref.~\cite{Siemonsen:2022ivj}.

\section*{III. PBH-NS encounter rates}

In the strong gravitational focusing regime, the 
PBH--NS encounter cross section is approximately 
$\sigma_{\rm enc}(u)\simeq2\pi GM_{\rm NS}r_c/u^2$, 
where $u$ denotes the relative velocity far from the NS.
Assuming that PBHs trace the dark matter distribution,
$n_{\rm PBH}(r)=f_{\rm PBH}\rho_{\rm DM}(r)/\mpbh$,
the encounter rate within a host galaxy is
\begin{equation}
 \Gamma_{\rm DURB}^{\rm gal}\simeq
 \frac{2\pi GM_{\rm NS}r_cf_{\rm PBH}}{\mpbh}
 \int d^3x\,
 \frac{n_{\rm NS}(r)\rho_{\rm DM}(r)}{u(r)}.
\end{equation}
The galaxy enhancement factor introduced in the Letter
can thus be written as
\begin{equation}
 \mathcal{B}_{\rm gal}=
 \frac{4\pi}{N_{\rm NS}^{\rm gal}}
 \int_0^\infty dr\,r^2n_{\rm NS}(r)
 \frac{\rho_{\rm DM}(r)}{\rho_\odot}
 \frac{v_0}{u(r)},
 \label{eq:host_enhancement_integral}
\end{equation}
where $N_{\rm NS}^{\rm gal}$ is the total number of NSs in the galaxy.

We consider an NFW dark matter halo
~\cite{Navarro:1996gj}, normalized to the local
dark matter density,
\begin{equation}
 \rho_{\rm DM}(r)=\rho_\odot
 \frac{R_0}{r}
 \left(\frac{1+R_0/r_s}{1+r/r_s}\right)^2,
 \label{eq:host_nfw}
\end{equation}
adopting representative Milky-Way-like parameters
$R_0=8.2$ kpc, $r_s=20$ kpc and
$\rho_\odot=0.4\,{\rm GeV\,cm^{-3}}$
~\cite{McMillan:2016,deSalas:2020hbh,Sofue:2020}.

For the NS population, we adopt a Dehnen profile
with inner slope $\gamma_{\rm D}=1$, corresponding
to a Hernquist distribution
~\cite{Dehnen:1993,Hernquist:1990be},
\begin{equation}
 n_{\rm NS}^{\rm D}(r)=
 \frac{N_{\rm NS}^{\rm gal}}{2\pi}
 \frac{a_{\rm NS}}{r(r+a_{\rm NS})^3},
 \label{eq:dehnen_ns}
\end{equation}
with $N_{\rm NS}^{\rm gal}=10^9$~\cite{Sartore:2010}.
To illustrate the dependence on the central
concentration of NSs, we consider $a_{\rm NS}=3$ kpc,
motivated by the characteristic scales of Galactic
pulsar distributions~\cite{Yusifov:2004fr,FaucherGiguere:2006},
and a more compact configuration with
$a_{\rm NS}=0.5$ kpc, comparable to the Galactic
bulge scale adopted in \cite{Sartore:2010}.

We model the radial dependence of the relative
velocity using the phenomenological prescription
\begin{equation}
 u_h^2(r)=u_{\rm min}^2+
 (v_0^2-u_{\rm min}^2)
 \frac{F(r/r_s)}{F(R_0/r_s)},
 \label{eq:halo_velocity}
\end{equation}
where $F(x)=[\ln(1+x)-x/(1+x)]/x$ follows from
the NFW circular velocity profile. We take
$v_0=220\,{\rm km\,s^{-1}}$ and introduce a velocity
floor $u_{\rm min}=50\,{\rm km\,s^{-1}}$ to avoid
unphysically small relative velocities.

Numerically evaluating Eq.~\eqref{eq:host_enhancement_integral}
with these profiles yields $\mathcal{B}_{\rm gal}\simeq 10$ for $a_{\rm NS}=3$ kpc,
while $\mathcal{B}_{\rm gal}\simeq100$
for $a_{\rm NS}=0.5$ kpc. We adopt this range of values to compute the maximum DURB spectral fluence, although we note that additional enhancements may arise in galactic nuclei due to the presence of dense NS populations and/or dark matter spikes around supermassive black holes~\cite{GondoloSilk:1999,Merritt:2004,AmaralSchiappacasse:2024}.

\vfill

\end{document}